\documentclass[%
 reprint,
superscriptaddress,
 amsmath,amssymb,
 aps,
]{revtex4-2}
\usepackage[utf8]{inputenc}
\usepackage{amsmath}
\usepackage{amsfonts}
\usepackage{braket}
\usepackage{comment}
\usepackage[normalem]{ulem}

\usepackage{physics}
\usepackage{xcolor}
\usepackage{lipsum}
\usepackage{graphics}
\usepackage{ulem}
\usepackage{graphicx}
\usepackage{dcolumn}
\usepackage{bm}
\usepackage{hyperref}
\usepackage{siunitx}
\usepackage{comment}
\usepackage{lmodern}   
\usepackage{color}
\usepackage{xcolor}
\usepackage{comment}
\usepackage{soul} 
\usepackage{graphics}
\usepackage{bbm}
\usepackage{amsfonts}
\usepackage{bbold}

\newcommand{\ad}{\hat a^\dagger}
\newcommand{\bd}{\hat b^\dagger}
\newcommand{\vac}{|0\rangle}
\newcommand{\bvac}{\langle 0|}
\newcommand{\dw}{\,\mathrm{d}\omega}

\begin{document}

\preprint{APS/123-QED}

\title{Structuring Entanglement with Spectral Vector Photons}

\author{Niladri Modak}
\email{niladri.modak@tuni.fi}
\affiliation{Tampere University, Photonics Laboratory, Physics Unit, Tampere, FI-33720, Finland}

\author{Thu Hoang}
\affiliation{Tampere University, Photonics Laboratory, Physics Unit, Tampere, FI-33720, Finland}

\author{Tayyab Yahya}
\affiliation{Tampere University, Photonics Laboratory, Physics Unit, Tampere, FI-33720, Finland}

\author{Lea Kopf}
\affiliation{VTT Technical Research Centre of Finland, Espoo, 02040, Finland}

\author{Rafael F. Barros}
\affiliation{Instituto de Física, Universidade de São Paulo, 05315-970 São Paulo, SP, Brazil}

\author{Robert Fickler}
\affiliation{Tampere University, Photonics Laboratory, Physics Unit, Tampere, FI-33720, Finland}

\date{\today}

\begin{abstract}
Quantum entanglement lies at the heart of quantum theory and is one of the most important resources for quantum technologies. 
Over the last years, photonic entanglement has been explored for increasingly complex light fields, e.g., photons that have a spatially varying polarization structure with applications in imaging, sensing, and high-dimensional quantum information.
Here, we extend the concept to the spectral domain by introducing spectral vector photons (SVPs), which are single photons with a spectrally varying polarization structure.
We demonstrate a simple approach to generate SVPs using only readily available birefringent crystals.
We further show that SVPs can be entangled with the polarization of another photon enabling the remote preparation of different polarization patterns and spectrally distributed entanglement patterns. 
Moreover, we reveal that by extending the concept of SVPs to both photons, more complex entanglement structures are formed where all polarization Bell states are found across their joint spectral distribution. 
Similar to their spatial counterparts, SVPs are expected to serve as a powerful tool for quantum technologies, with spectroscopy being the most predictable application along with quantum communication due to their natural compatibility with standard fiber infrastructure.

\end{abstract}

\maketitle


\section{Introduction}
\label{sec:intro}

Photonic entanglement has always been at the forefront of quantum science and promising future technologies such as unconditionally secure information transmission, super-resolved sensing and imaging, or quantum computing \cite{horodecki2009quantum,zhang2024entanglement}.
Using the polarization degree of freedom (DOF) to encode quantum states has been one of the most successful implementation strategies from fundamental research studies \cite{shalm2015strong,giustina2015significant,slussarenko2017unconditional} to advanced applications \cite{yin2017satellite}.

Building on this continuous success, more advanced schemes using photonic entanglement have been explored by invoking other DOFs of light such as its transverse spatial structure or the photon’s temporal/spectral shape.
While both approaches, i.e., exploring entanglement in the spatial or temporal/spectral domain, have progressed a lot over the last decades \cite{erhard2020advances,he2022towards,forbes2025progress,malik2026high}, their combination with polarization is only studied using spatial structures on a large scale. 
By superimposing different spatial modes that each have a uniform polarization, spatially varying polarization patterns, so-called spatial vector modes, are formed \cite{zhan2009cylindrical,rubinsztein2017roadmap} with unique features such as vortex links and knots\cite{larocque2018reconstructing} or skyrmionic topologies \cite{shen2024optical}.
They have found technological applications in optical communication schemes, nonlinear optical conversion processes, laser processing, and advanced imaging modalities, to name a few \cite{rubinsztein2017roadmap,forbes2021structured,he2022towards}. 
In the quantum domain, spatial vector modes have been used to enhance quantum communication schemes \cite{sit2017high,cozzolino2019high}, control quantum frequency conversion processes \cite{barros2025controlling}, and generate complex spatial entanglement patterns across a photon's transverse extent \cite{fickler2014quantum,d2016entangled,gao2024full,gao2025generation}.

Despite the fact that spatial vector modes have attracted a lot of attention in classical and quantum optics, similar studies using polarization along with the temporal or spectral DOF of light are rare, especially in the quantum domain.
Although there have been many studies on classical light pulses with a temporally varying polarization vector, e.g., to enable optical centrifuges \cite{karczmarek1999optical} or advanced schemes to perform polarization pulse shaping \cite{brixner2001femtosecond}, similar demonstrations for single photons and quantum correlations are missing.
An even sparser situation is found for its complementary domain, i.e., light fields with a complex polarization pattern across its frequency distribution.
Only recently was it shown that ultra-short laser pulses in combination with a birefringent material can be used to generate two coherent orthogonally polarized trailing light pulses, which results in a wavelength-dependent polarization vector \cite{Kopf_21}.
In the quantum domain, spectral phase shaping has been used to only switch the polarization state of entangled photon pairs between different Bell states, one state at a time \cite{dayan2007spectral}.
However, a complete spectral structuring of polarization states of photons has not been explored, despite the fact that such states are naturally compatible with single-mode fibers or integrated quantum photonic chips and thus are promising information carriers for technological applications.

\begin{figure*}[htb!]
\centering
\includegraphics[width=\linewidth]{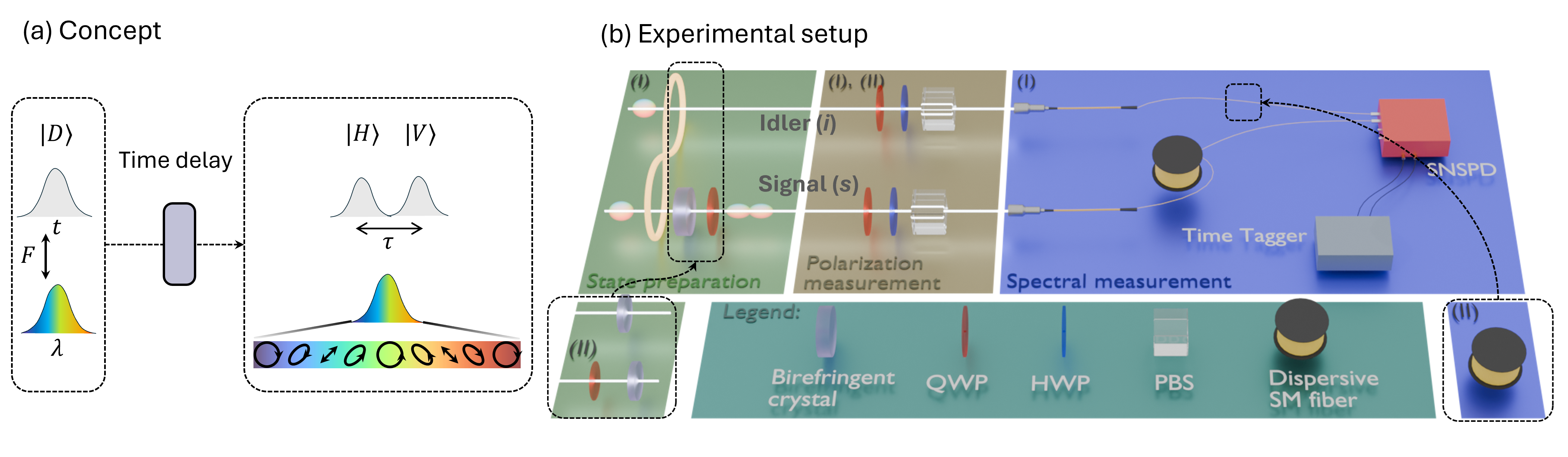}
\caption{\textbf{Schematics of the concept and experimental setup to generate and entangle spectral vector photons (SVPs).}
(a) Concept. SVPs are generated by introducing a temporal delay between two orthogonal polarization components of an ultra-short photon (here $H$ and $V$). 
(b) Experimental setup. First, spectrally uncorrelated, polarization-entangled photon pairs are generated (not shown for simplicity). 
(I) The idler photon heralds the generation of its entangled partner (signal), whose polarization is spectrally structured by passing through a birefringent crystal. A subsequent quarter wave plate (QWP) is added to further tune the polarization pattern.
The resulting polarization pattern is revealed through spectrally resolved polarization tomography using a half wave plate (HWP), a QWP, a polarizing beam splitter (PBS) and a long single-mode (SM) fiber imparting dispersive Fourier transformation \cite{godin2022recent}.
The arrival times of both photons are recorded by single-photon superconducting nanowire detectors (SNSPDs) and correlated using a time tagger. 
(II) More complex entanglement structures are obtained by shaping the idler photon using a second birefringent crystal. 
The joint entanglement structure of the photon pair can be obtained using a second set of spectrally resolved polarization measurements (analogous to the signal).
}
\label{fig1}
\end{figure*}

Here, we fill this gap by generating and entangling single photons whose polarization changes across their spectrum, which we term spectral vector photons (SVPs).
We show that when generating spectrally uncorrelated photon pairs with entangled polarization, a simple birefringent material suffices to induce a spectrally varying polarization pattern resulting in an SVP that is quantum-correlated with the polarization of its partner photon.
We further demonstrate that it is possible to remotely control the spectral polarization pattern by virtue of entanglement.
Additionally, we verify the non-classicality of these correlations with a spectrally resolved Bell test in polarization and show that the Bell values exceed the classical limit by around eight standard deviations across the entire spectrum of the SVP.
More importantly, we go one step further to spectrally structure both photons 
and show that if done appropriately, all four maximally entangled Bell states can be found simultaneously within the joint spectral distribution of a photon pair.
The demonstration of SVPs and their entanglement will open the door to technological applications benefiting from conceptual analogies to the well-studied spatial domain as well as novel schemes profiting from the advantages of a fully flexible choice of all possible DOF.


\section{Results}\label{sec2}

\subsection*{Observation and remote control of spectral vector photons}

To generate SVPs, we take inspiration from their classical counterparts \cite{Kopf_21} and start by considering an ultra-short, spectrally pure single photon whose polarization state is in a balanced superposition of horizontal ($H$) and vertical ($V$) polarization. 
We then introduce a temporal delay $\tau$ between the $H$ and $V$ polarization components such that both parts are just not overlapping anymore, resulting in a linear spectral phase $\varphi(\lambda)=2\pi\tau c/\lambda$ between them.
Here, $\varphi(\lambda)$ is defined up to its sign, set by the birefringence from the c, and a constant offset $\varphi_0$, both of which only shift the polarization pattern along the spectrum (see the Supplementary Information (SI) \cite{SM} for details).
The resulting quantum state is

\begin{eqnarray}
\ket{\phi}&=&\frac{1}{\sqrt{2}}G(\lambda)\left(\ket{H}+e^{i\varphi(\lambda)}\ket{V}\right)
\label{Eq.svp_Single}
\end{eqnarray}
where $G(\lambda)$ is the normalized spectral amplitude (ideally Gaussian)
Hence, the polarization state of the photon evolves continuously across its spectrum -- from right-circular through diagonal to left-circular and anti-diagonal as graphically depicted in  Fig.~\ref{fig1}\,(a).
Note that for clarity we describe the quantum state using wavelength as a tuning parameter to enable structuring of the spectral polarization pattern of the photon. A detailed theoretical description incorporating also spectral modes is given in the SI \cite{SM}. 

In our experiment, we realize this scenario by first generating a signal ($s$) and idler ($i$) photon pair using spontaneous parametric down-conversion (SPDC) driven by an ultra-short laser pulse at a central wavelength of 780\,nm with around 220\,fs pulse length.
We utilize a type-I 10\,mm long periodically poled lithium niobate crystal with a poling period of  20.3\,µm, which emits nearly degenerate photon pairs at a central wavelength of $1560\,\text{nm}$ \cite{horoshko2024few}.
The nonlinear crystal is placed in a Sagnac interferometer to generate polarization entanglement in the form of $\ket{\Phi}=\frac{1}{\sqrt{2}}\left(\ket{H_s}\ket{H_i}+\ket{V_s}\ket{V_i}\right)$.
Through a subsequent spectral filtering with a bandpass filter, we achieve spectrally pure photon pairs with a bandwidth of around 12\,nm. 
A sketch of the setup is shown in Fig.~\ref{fig1}\,(b) with a more detailed experimental setup provided in the SI \cite{SM}.
The signal photon passes then through a 2\,mm thick birefringent crystal ($\beta$-barium borate, BBO, negatively birefringent) that introduces the required group delay $\tau\sim350$\,fs between its $H$ and $V$ components.
Such a biphoton state can be written as
\begin{eqnarray}
\ket{\phi_1}&=&\frac{1}{\sqrt{2}}G(\lambda_s,\lambda_i)\left(\ket{H_s}\ket{H_i}+e^{i\varphi(\lambda_s)}\ket{V_s}\ket{V_i}\right),
\label{Eq.svp1}
\end{eqnarray}
where $G(\lambda_s,\lambda_i)=G(\lambda_s)G(\lambda_i)$ labels the two separable, normalized spectral envelopes of signal and idler. We then project the idler photon on diagonal polarization $\ket{D_i}$ using a QWP, HWP, and PBS followed by an SNSPD.
By measuring the coincidence of signal and idler photons with a time tagger (TT) we remotely prepare the signal photon in the SVP state as given in Eq.~\eqref{Eq.svp_Single}.
%

To resolve the spectral structure of the SVP, we perform spectrally resolved polarization tomography on the SVP.
The polarization tomography is implemented using a set of QWP, HWP, and PBS.
The spectrum is resolved by sending the SVP through a single-mode fiber spool whose chromatic dispersion ($\sim120\,\text{ps/nm}$) is used to map wavelength onto arrival time \cite{godin2022recent} (see Methods section for the details of spectral measurements). 
The polarization-dependent spectrum is then obtained from the coincidence histogram measured by the TT.

\begin{figure}[h!]
\centering
\includegraphics[width=0.85\linewidth]{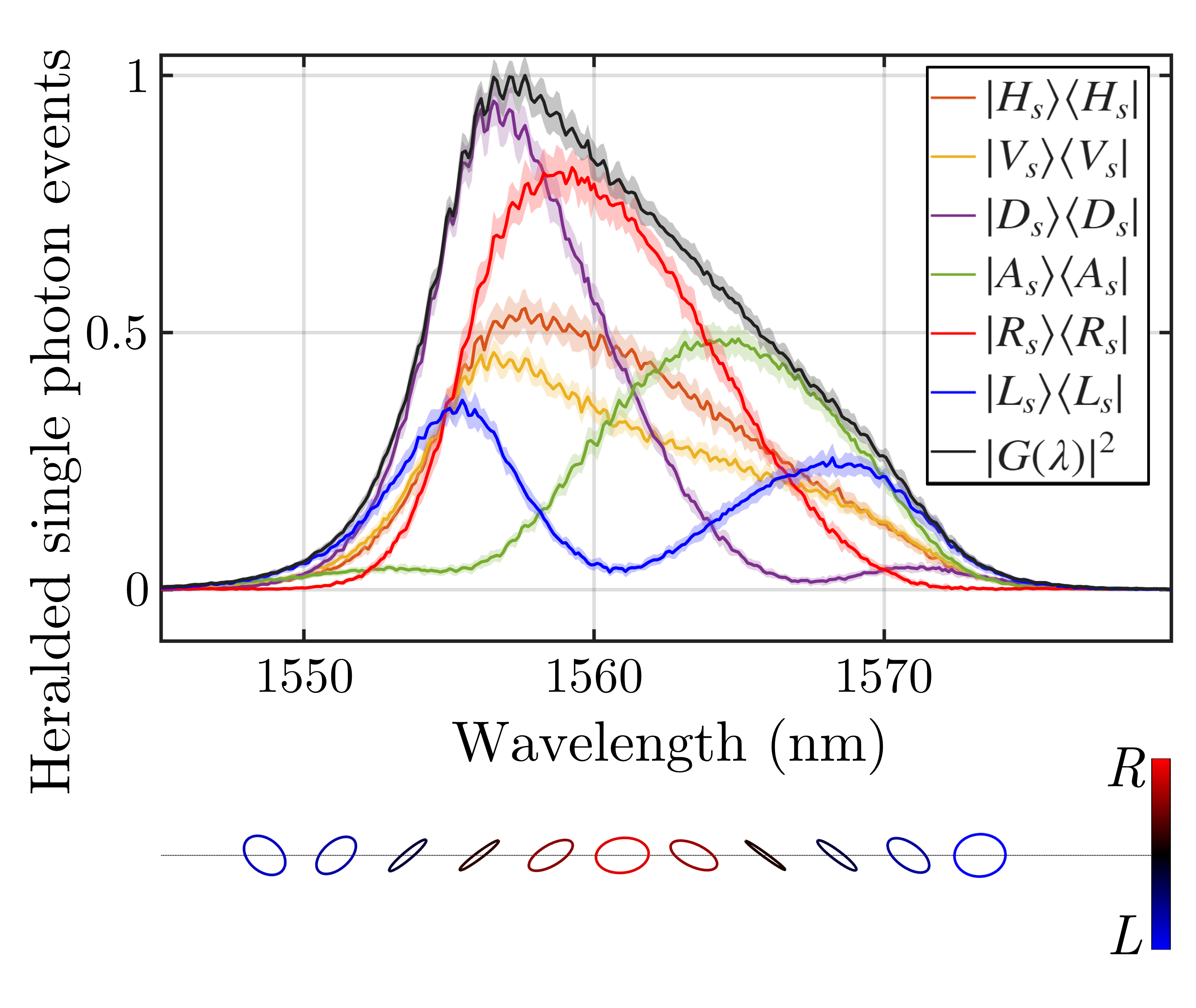}
 \caption{\textbf{Heralded SVPs.}
Normalized wavelength-resolved heralded single-photon detections for the polarization projections $\ket{P_s}\bra{P_s}$ with $P\in\{H,V,D,A,R,L\}$, corresponding to horizontal, vertical, diagonal, anti-diagonal, right- and left-circular polarization. 
The intensity envelope $|G(\lambda)|^2$ is shown in black.
Shaded bands denote the standard deviation of $20$ measurements each with $1$ minute integration time. 
The reconstructed polarization ellipses \cite{goldstein2017polarized} across the spectrum are shown beneath the graph.
The red to blue colour gradient of the ellipses indicates the transition from right to left circular polarization through linear polarization (black).
}\label{fig2}
\end{figure}

Fig.~\ref{fig2} shows experimentally measured heralded single photon detection events as a function of wavelength for different polarization projections and the inferred polarization pattern.
We see that although in reality the spectral envelope (displayed in Fig.~\ref{fig2} in black) deviates from a perfect Gaussian, the spectral shape of the photon varies with different polarization projections resulting in spectrally varying polarization ellipses that agrees with theoretical prediction (see SI \cite{SM} for corresponding theoretical plots).

\begin{figure*}[t!]
\centering
\includegraphics[width=0.99\linewidth]{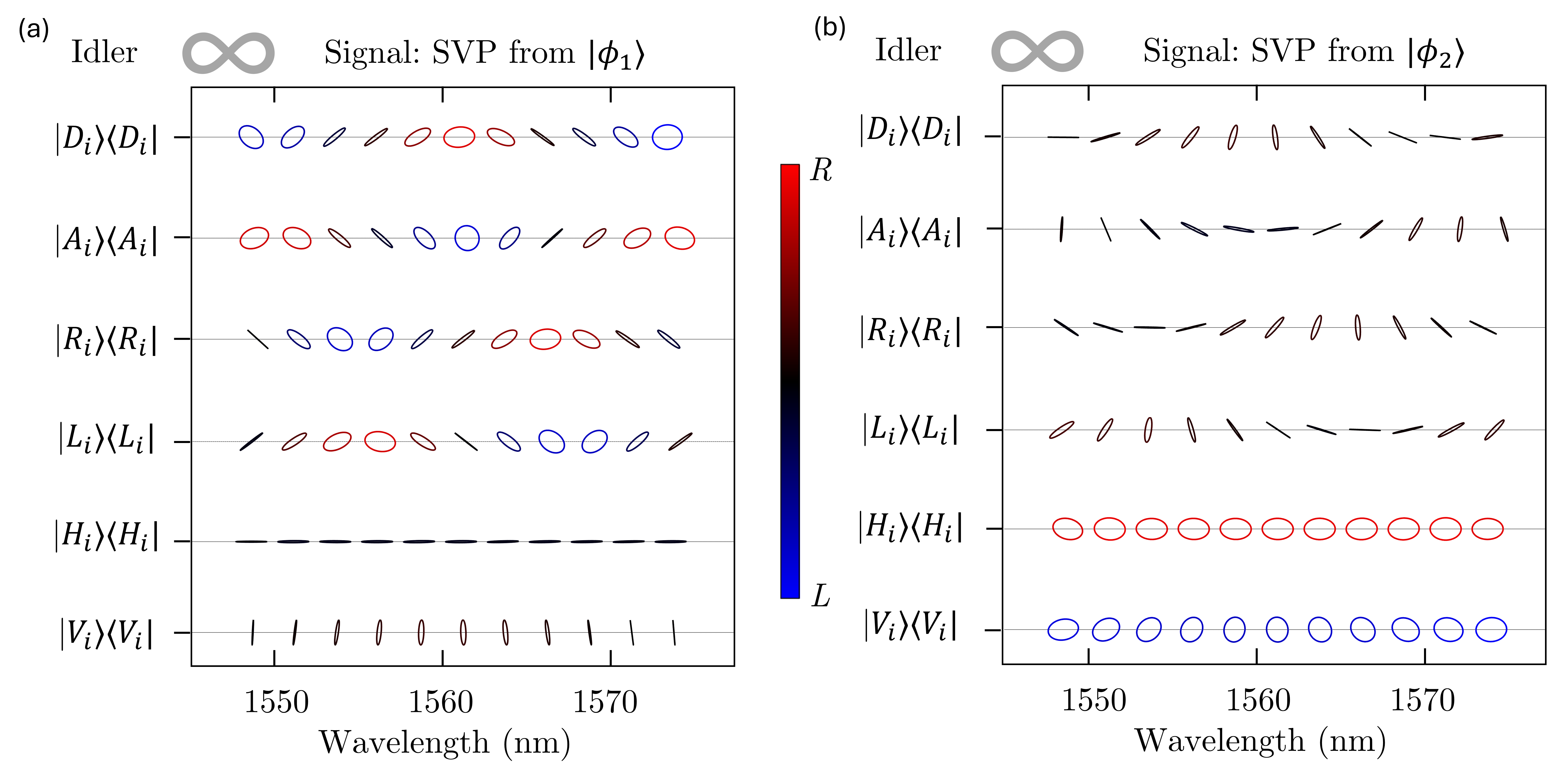}
 \caption{\textbf{Nonlocal and local tunability of entangled SVPs.}
    (a) Remotely tunable SVP heralded from $\ket{\phi_1}$ as described by Eq.~\eqref{Eq.svp1}.
    Each row shows the measured polarization pattern of signal on the different polarization projections $\ket{P_i}\bra{P_i}$ of the heralding idler photon.
    The colour indicates the handedness similar to Fig.~\ref{fig2}.
    Uniform polarization pattern is observed from projections on $\ket{H_i}$ and $\ket{V_i}$.    
    (b) The SVP patterns can be further locally tuned by adding wave plates into the SVP's path. 
    Here, inserting a QWP results in $\ket{\phi_2}$ described by Eq.~\eqref{Eq.svp2}, which yields an SVP containing rotating linear polarizations with the exceptions again being idler projections on $\ket{H_i}$ and $\ket{V_i}$.
    The colourbar indicates handedness of polarization.
    }\label{fig3}
\end{figure*}

We further take advantage of the polarization-entanglement and remotely control the structure of the SVP by projecting the heralding idler photon onto different polarizations.
Eq.~\eqref{Eq.svp1} shows that the projections of the idler photon on polarizations $\ket{D_i}$, $\ket{A_i}$, $\ket{R_i}$, and $\ket{L_i}$ result in SVPs with differing polarization patterns.
This is because the idler projections herald signal photons in balanced superpositions of $H$ and $V$, however, with different relative phases leading to spectrally shifted SVPs.
In contrast, when projecting the heralding idler photon on $\ket{H_i}$ or $\ket{V_i}$ no polarization pattern is formed.
In these cases the signal photon's polarization is $H$ or $V$ such that the birefringent crystal only induces a global delay (global spectral phase factor) and thus its polarization remains uniform across the spectrum.
To experimentally show this remote tunability of the SVPs, we perform the same polarization tomography of the SVP for different heralding polarization states as shown in Fig.~\ref{fig3}\,(a). 
We observe the expected spectral shift of the polarization pattern as well as the uniform polarization for the respective heralding polarizations.

The polarization pattern of an SVP can further be tuned locally by introducing wave plates after the birefringent crystal, e.g., a QWP transforming linear to circular polarizations, such that the bi-photon state becomes
\begin{eqnarray}
\ket{\phi_2}&=&\frac{1}{\sqrt{2}}G(\lambda_s,\lambda_i)\left(\ket{R_s}\ket{H_i}+ie^{i\varphi(\lambda_s)}\ket{L_s}\ket{V_i}\right)
\label{Eq.svp2}
\end{eqnarray}
This transformation results in heralded SVPs that only exhibit linear polarizations whose rotation angle varies across the wavelength as shown in Fig.~\ref{fig3}\,(b).
Again, this evolution can be remotely tuned by heralding with different idler polarization states.
Projections on $H$ and $V$ do not generate an SVP as before.

\subsection*{Spectrally resolved Bell test}
The observed change of an SVP's spectral polarization pattern depending on the heralding polarization qualitatively already shows that the SVP is entangled with the polarization of its partner photon.
However, to demonstrate this feature more quantitatively, we perform a spectrally resolved entanglement witness between the two photons in the form of Bell--CHSH inequality measurements \cite{Clauser_1969}. 
We do so by keeping the bi-photon state as described by Eq.~\eqref{Eq.svp2} and measuring the polarization correlations between the signal and idler photons at different wavelengths.
Here, the SVP is projected onto a linear polarization basis rotated by the typical Bell angles $\{22.5^\circ,112.5^\circ\}$ and $\{-22.5^\circ,67.5^\circ\}$ while the idler photon is measured in the $\{D,A\}$ and $\{R,L\}$ bases.

\begin{figure}[t!]
\centering
\includegraphics[width=0.8\linewidth]{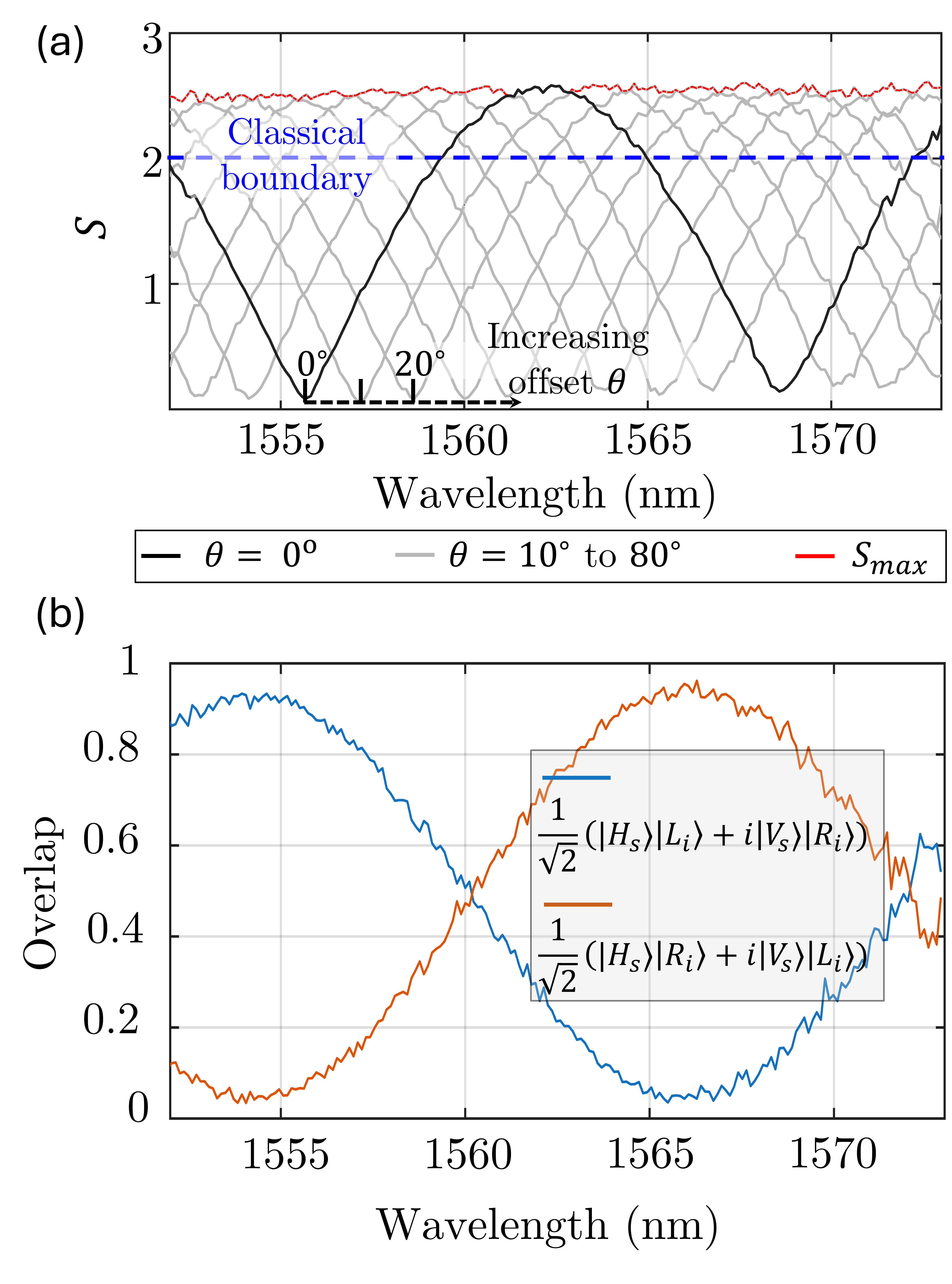}
\caption{\textbf{Spectrally varying entanglement in SVP.} 
(a) Spectrally resolved Bell--CHSH test to verify entanglement.
The Bell--CHSH values $S$ for the state given by Eq.~\eqref{Eq.svp2} (black line) show a maximal violation of the classical bound of 2 at the wavelength $\lambda\sim1562$\,nm with $S=2.58$.
The grey curves illustrate the measurements performed when the measurement basis is rotated in increments of $10^{\circ}$.
Together, the measurements violate the Bell--CHSH inequality in all wavelength regions, as shown by highlighting $S_{max}$ in red, thus verifying entanglement of the SVP across its full spectrum.
(b) Spectrally resolved overlap of two Bell states defined as $\tfrac{1}{\sqrt2}(\ket{H_sR_i}+i\ket{V_sL_i})$ and $\tfrac{1}{\sqrt2}(\ket{H_sL_i}+ i \ket{V_sR_i})$ with the reconstructed density matrix of the entangled SVP $\ket{\phi_2}$ given by Eq.~\ref{Eq.svp2}.}\label{fig4}
\end{figure}

With this setting, we evaluate the Bell--CHSH value $S$ for each wavelength and find that it surpasses the classical limit of 2 within the spectral region $\sim[1560,1564]$\,nm with a maximal value of $S_{\max}=2.58\pm0.07$ at $\sim1562$\,nm as shown in Fig.~\ref{fig4}\,(a) in black.
The strong wavelength dependence of $S$ stems from the rotating polarization vector of the SVP over its spectrum.
Because the utilized Bell angles lead to a maximal violation for exactly one specific polarization state, they fit certain wavelength regions where the local polarization rotation of the SVP matches this required Bell state.
For the remaining wavelength regions the measurement settings need to be adjusted.
For an SVP exhibiting a rotation of linear polarizations, it is particularly easy to find a suitable set of Bell angles by offsetting the rotation angle $\theta$ of the linear polarization projection (see the Methods for more information).
When rotating the angle of the measurement basis of the SVP in steps of $10^{\circ}$, we obtain a set of $S(\lambda_s)$ curves each exceeding the classical bound in different regions.
In Fig.~\ref{fig4}\,(a), we show all measured spectrally varying Bell--CHSH values in grey and plot the maximal values of all measurements as an envelope in red.
Hence, for suitably chosen measurement bases the Bell--CHSH inequality witnesses entanglement across the entire wavelength spectrum of the SVP, verifying the non-classicality of our state.
Moreover, this behavior shows that the state remains entangled, even with a spectrally dependent polarization entanglement structure. 
 
\begin{figure*}[htb]
\centering
\includegraphics[width=0.99\linewidth]{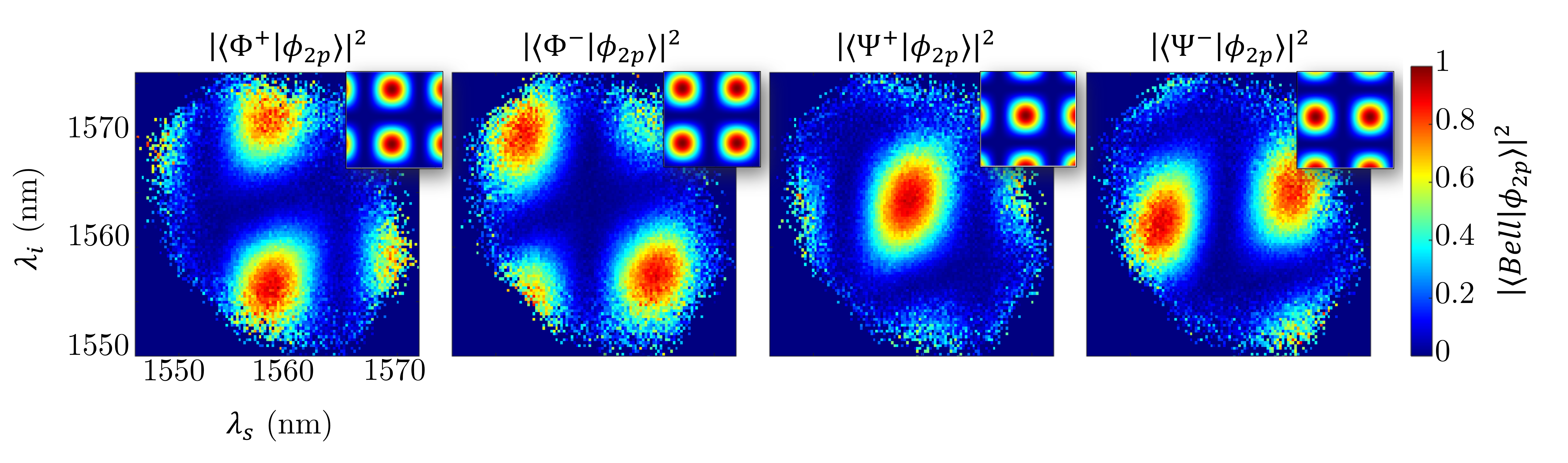}
\caption{\textbf{Full spectral structuring of entanglement with an entangled SVP pair.}
Overlap of the reconstructed bi-photon polarization state with the four Bell states $\{\ket{\Phi^\pm},\ket{\Psi^\pm}\}$, respectively, derived from the experimentally reconstructed wavelength-resolved density matrices. 
The overlap with each Bell state has a maximal value of more than $90\%$. 
The entanglement structures evolve continuously and periodically across the joint spectrum as predicted by Eq.~\eqref{eq.ent}, limited only by the experimental intensity envelope. The corresponding simulations without a spectral envelope are shown as insets.
}\label{fig5}
\end{figure*}
%
A more convenient way of investigating the generated state and its entanglement behavior is to express it in terms of Bell states, which form a complete basis for the four-dimensional bi-photon state \cite{nielsen2001quantum}. 
We can rewrite the state $\ket{\phi_2}$ as
\begin{eqnarray}
    \ket{\phi_2}&&=G(\lambda_s,\lambda_i) e^{i\varphi(\lambda_s)/2} \times \nonumber \\
    &&\Big[\cos(\varphi(\lambda_s)/2)\, \tfrac{1}{\sqrt2}(\ket{H_sR_i}+i\ket{V_sL_i})
\nonumber \\
&&-\,i\sin(\varphi(\lambda_s)/2)\, \tfrac{1}{\sqrt2}(\ket{H_sL_i}+ i \ket{V_sR_i})\Big].
\label{Eq.svp2_structure}
\end{eqnarray}
We see that the state oscillates between two of orthogonal Bell states $\tfrac{1}{\sqrt2}(\ket{H_sR_i}+ i\ket{V_sL_i})$ and $\tfrac{1}{\sqrt2}(\ket{H_sL_i}+ i \ket{V_sR_i})$ depending at which wavelength the SVP is detected.
In the experiment, we reconstruct the two-photon density matrix at each signal wavelength and determine its overlap with the respective Bell states (see Fig.~\ref{fig4}\,(b)). 
We find that the entanglement is indeed spectrally structured, which is in good agreement with Eq.~\eqref{Eq.svp2_structure}. 
In the SI \cite{SM}, we show that the equivalent behavior can be found for the state Eq.~\eqref{Eq.svp1}.  

\subsection*{Structuring entanglement across the joint spectrum}

So far, only one of the two photons is transformed into an SVP. 
However, we can increase the complexity of the generated state and thus the structuring capabilities by modulating both photons. 
By doing so we are able to generate an entangled state in which all four Bell states can be found simultaneously.
For that, we put a stack of two $2\,\text{mm}$ thick BBOs in the path of the signal photon producing an adequate birefringent group delay of $\tau\sim 550$~fs, however, we now pass it first through a quarter wave plate oriented at 45$^\circ$. 
Additionally, we put a second similar BBO configuration in the idler photon path and add a second single mode fiber spool to the detection scheme of the idler photon to enable spectrally resolved measurements (see Fig.~\ref{fig1}\,(b) (II)). 
When expressed in terms of Bell states, the resulting bi-photon state takes the form
\begin{eqnarray}
\ket{\phi_{2p}}=&& G(\lambda_s,\lambda_i)e^{i(\varphi(\lambda_s)+\varphi(\lambda_i))/2}\times\nonumber\\
&\Bigg[&i\cos{(\varphi(\lambda_s)/2)}\ \sin{(\varphi(\lambda_i)/2)} \ket{\Phi^+} \nonumber\\  &+&\sin{(\varphi(\lambda_s)/2)}\ \sin{(\varphi(\lambda_i)/2)} \ket{\Phi^-}\nonumber \\ &-&\cos{(\varphi(\lambda_s)/2)}\ \cos{(\varphi(\lambda_i)/2)} \ket{\Psi^+}\nonumber \\  &+& i\sin{(\varphi(\lambda_s)/2)}\ \cos{(\varphi(\lambda_i)/2)} \ket{\Psi^-}\Bigg]
\label{eq.ent}
\end{eqnarray}
We see that the polarization entanglement is structured in a grid-like pattern oscillating between all four Bell states $\{\ket{\Phi^\pm}=\tfrac{1}{\sqrt2}(\ket{H_sR_i}\pm\ket{V_sL_i})\}$ and $\{\ket{\Psi^\pm}=\tfrac{1}{\sqrt2}(\ket{H_sL_i}\pm\ket{V_sR_i})\}$ across the bi-photon joint spectral distribution, as shown in the insets of Fig.~\ref{fig5}. 
Specifically, the state oscillates between the Bell states $\{\ket{\Phi^\pm}\}$ for a varying signal wavelength $\lambda_s$ when we choose an idler wavelength $\lambda_i$ appropriately.
Similarly, for a different idler wavelength, the state oscillates between the Bell states $\{\ket{\Psi^\pm}\}$.
Note that adding a QWP in the path of the idler photon would allow a basis change for the idler photon and, thus, the use of the common notation of the Bell states.

As before, the two photons are detected using SNSPDs and correlations are recorded using a time tagger.
However, to gain information not only about their relative spectra through their time-of-arrival measurements but also about the joint global spectral positions, we additionally require a temporal reference.  
This reference is generated by detecting a small part of the pump pulse driving the SPDC \cite{shukhin2024two}.
The final measurements consists of three-fold coincidences of the signal and idler photon pair and the reference pulse (see Methods section for more details on the measurement of the joint spectrum).
To perform full polarization tomography on the joint state, we record the joint spectral distribution for all 36 polarization combinations spanning a modal space of around $6.7\times10^3$ modes consisting of around $82$ spectral macro-bins per photon (from 165 initial bins per photons).
All 36 joint spectral measurements are shown in the SI \cite{SM}.
From these measurements, we reconstruct the spectrally varying density matrix of the two-photon state using maximum-likelihood estimation, with which we can evaluate the state's overlap with the four Bell states.
Each Bell state is recovered with a maximum fidelity exceeding $90$\% as shown in Fig.~\ref{fig5}.
The measured entanglement structures show the expected periodic oscillation between all Bell states.

\section{Conclusions and Outlook}\label{sec3}
In summary, we have introduced and experimentally demonstrated that single photons can exhibit polarizations structures across the spectrum which leads to interesting entanglement patterns across the joint spectral distribution of photon pairs. 
The presented spectral structuring scheme requires only readily available birefringent materials, which ensures that it can be applied to a broad variety of applications without specialized resources. 
The generated bi-photon entanglement further enables the remote preparation of different spectral vector photons, which will be interesting to explore in the context of quantum spectroscopic schemes inspired by their classical counterpart \cite{Kopf_21}. 
Here, analyzing the heralding photon simultaneously in all six polarization states -- the four superposition heralds ($D$, $A$, $R$, $L$) yield SVPs with complementary, quarter-period-shifted polarization patterns (see Fig.~\ref{fig3}), while the $H$ and $V$ heralds provide a spectrally uniform reference.

We further studied the entanglement of two spectral vector photons, for which we tested the bi-photon polarization state in over $10^4$ spectral modes (bins).
We found that depending on the combination of the two photons' wavelengths, all possible Bell states can be found, which hints at the increased information capacity available when additional DOFs such as the photon's spectrum are leveraged.
Thus, the extension to higher-dimensional quantum states using, e.g., spectral modes \cite{kues2017chip} in combination with polarization will be an interesting avenue to explore. 
Because both domains are largely unaffected by atmospheric turbulence, applying spectral vector photons and their high-dimensional counterparts to free-space quantum links will be a promising approach to next-generation quantum communication schemes.
Moreover, due to their natural compatibility to fibers and waveguides, applications in fiber-based quantum communication \cite{tittel1998violation,gisin2007quantum,sibson2017chip}, integrated quantum circuits \cite{qiang2018large,adcock2019programmable}, and on-chip quantum sensors \cite{hopker2019integrated} are another promising field of applications. 
However, in these cases frequency dispersion management will become essential.

Spectrally structuring the polarization of single and entangled photons will also provide an additional handle in quantum frequency conversion processes, e.g., in the context of spectral or temporal mode control \cite{brecht2015photon}. 
Here, inspired by our recent contribution in the spatial domain \cite{barros2025controlling}, spectral vector photons along with their classical versions will be an essential ingredient to allow custom-tailoring quantum states across many frequency bands to their desired applications.
Besides that, in our scheme, fixed polarization projections of both photons are expected to either convert the polarization entanglement into spectral entanglement or leave the joint spectrum separable, as already hinted by the raw joint spectra presented in SI \cite{SM}. 
It would be even more interesting to investigate this aspect with spectrally correlated photon pairs, which would extend our scheme from two-dimensional spectral entanglement towards polarization-controlled high-dimensional spectral entanglement.

Finally, the presented concept can also be extended to include the spatial domain as was shown recently for classical light fields \cite{kopf2024correlating,fickler2024higher}.
Given that recent results for spatial vector photons have characterized polarization-entangled states of more than $10^6$ modes \cite{gao2024full}, a combination with our findings will extend the number of controlled modes to around $10^{10}$ or more. 
In addition to this vastly increased modal space, such quantum states will also be interesting to explore in terms of their topological features inspired by recent results in the classical domain \cite{ornelas2026tunable} as well as interesting non-local features invoking only spatial and polarization states \cite{ornelas2024non}.
Despite latest developments in detector technologies enabling direct spatial resolution \cite{fleming2025high}, the characterization of such a huge mode space will pose significant challenges in terms of measurement techniques and data processing and handling. 
Nevertheless, our results are paving the way for a variety of future studies benefiting from the similarities to the large body of successful work of their spatial counterparts, while also leveraging the differences. 
\section{Methods}\label{sec4}
\subsection{Spectral measurement of single and bi-photon states}
\paragraph{Single photon spectral measurement --} We perform a dispersive Fourier transformation in single-mode fiber spool (chromatic dispersion $\sim120\,\text{ps/nm}$, with approximate total length 7~km) to reconstruct the single-photon spectra from temporal measurements~\cite{godin2022recent}.
The chromatic dispersion of the fiber maps the photon's wavelength onto its arrival time, stretching the photon from its coherence time of $\sim300$~fs (for the 12~nm bandwidth) to $\sim1.4$~ns (FWHM). 
The temporal-to-spectral conversion is characterized with the $12\,\text{nm}$ bandpass filter with known specifications, which was placed in the photon path (see SI for detailed experimental setup \cite{SM}).
When recording a photon's arrival time (in coincidence with its partner photon or  triple-coincidence with the partner and laser-reference as mentioned in the following paragraph), we achieve a spectral binsize less than $\!0.15\,\text{nm}$.
However, the ultimate spectral resolution is limited by the timing jitter of the detection system combining the jitter $\sim25$~ps of our SNSPDs and $\sim8$~ps for the TT.

\paragraph{Bi-photon joint spectral measurement --}
To measure the bi-photon joint spectra, the other (idler) photon is also sent through a different dispersive fiber (chromatic dispersion $\sim170\,\text{ps/nm}$ with approximate total length 10~km), therefore, both photons' wavelengths are mapped onto their distinct arrival times. 
We record three-fold coincidences of the signal and idler and a small part of the pump laser driving the SPDC ($\sim220\,\text{fs}$, $80\,\text{MHz}$) as a reference pulse.
From these coincidences we construct a two-dimensional histogram whose axes are given by the temporal delays between the reference and the two individual photons.
With
\begin{equation}
x = t_{\mathrm{ref}} - t_s, \qquad y = t_i - t_s ,
\end{equation}
Using these, we can define the physical arrival-time of the two photons relative to the reference as
\begin{equation}
T_s = -x, \qquad T_i = y-x.
\end{equation}
The physical arrival-times are converted to wavelengths $\lambda_s$ and $\lambda_i$ with the same Fourier transformation that is applied in the single-photon scheme.
In this way we record the joint spectra in total $165\time 165$ spectral bins.
However, the two-photon polarization density matrix is reconstructed in spectral macro-bin constructed by combining 2$\times$2 neighbouring original bins in $(\lambda_s,\lambda_i)$. 
This increases the number of coincidence counts per bin and reduces the computation time, while the resulting bin width becomes $\approx0.3$~nm.

\subsection{Measurement settings for Bell--CHSH test}
The idler photon is measured in the $\{D,A\}$ and $\{R,L\}$ bases, as projections in these mutually unbiased bases herald the signal photon in a polarization that results in the generation of an SVP. 
The SVP is analyzed in the Bell-angle bases, i.e., the linear-polarization settings with $\{22.5^{\circ}+\theta,\,112.5^{\circ}+\theta\}$ and $\{-22.5^{\circ}+\theta,\,67.5^{\circ}+\theta\}$, where $\theta$ is an angle that is zero for the conventional Bell-angle measurement. 
For $\theta=0^{\circ}$, the Bell--CHSH inequality is violated only within 1560 to 1564\,nm. 
Increasing $\theta$ in increments of $10^{\circ}$ up to $\theta=90^{\circ}$ shifts the region exceeding the classical bound continuously across the spectrum. 
When taking all these measurements into account, the Bell--CHSH inequality is violated at every wavelength showing that the state is entangled throughout the whole spectrum. 
Note that a $90^{\circ}$ rotation of the linear polarization maps the measurement basis back onto itself and, therefore, the violation region at $\theta=90^{\circ}$ coincides with that at $\theta=0^{\circ}$.

\begin{acknowledgments}
The authors acknowledge the helpful discussions with Jaime Moreno Zuleta.
NM acknowledges the financial support from the Photonics Research and Innovation Flagship (PREIN - Decision 346511). 
TY acknowledges the financial support from the Erasmus + : Erasmus Mundus program of the European Union under Convention No. 101128124—EUROPHOTONICS—ERASMUS-EDU-2023-PEX-EMJMMOB.
LK acknowledges support by the Postdoctoral Programme for Research Institutes in Finland funded by the Finnish Government.
RF acknowledges the support of the Research Council of Finland through the Academy Research Fellowship (decision 332399) and through the project BIQOS (decision 358134), and  European Research Council (ERC) Starting Grant TWISTION (101042368).
\end{acknowledgments}

\appendix


\bibliography{sn-bibliography.bib}

%

\clearpage
\onecolumngrid                    
\begin{center}
  {\large\bfseries Supplementary Information:\\[2pt]
  Structuring Entanglement with Spectral Vector Photons}
\end{center}
\vspace{1em}

\setcounter{section}{0}\setcounter{equation}{0}
\setcounter{figure}{0}\setcounter{table}{0}
\renewcommand{\thesection}{S\Roman{section}}
\renewcommand{\theequation}{S.\arabic{equation}}
\renewcommand{\thefigure}{S\arabic{figure}}
\renewcommand{\thetable}{S\arabic{table}}
\renewcommand{\theHsection}{S\arabic{section}}
\renewcommand{\theHequation}{S\arabic{equation}}
\renewcommand{\theHfigure}{S\arabic{figure}}
\renewcommand{\theHtable}{S\arabic{table}}
\makeatletter\@removefromreset{equation}{section}\makeatother
\section{Theoretical framework of spectral vector photons}
\subsection{Entangled photon source}
We label the signal and idler modes by their polarization $p\in\{H,V\}$ and angular frequency $\omega$, with annihilation operators $\hat a_p(\omega)$ (signal) and $\hat b_p(\omega)$ (idler) satisfying
\begin{equation}
[\hat a_p(\omega),\ad_{p'}(\omega')]=\delta_{pp'}\,\delta(\omega-\omega'),\qquad
[\hat b_p(\omega),\bd_{p'}(\omega')]=\delta_{pp'}\,\delta(\omega-\omega'),
\end{equation}
while all signal operators commute with all idler operators. 
A polarizer in the signal photon arm, set to $(\theta,\chi)$, transmits the mode
\begin{equation}
\hat a_{\theta,\chi}(\omega)=\cos\theta\,\hat a_H(\omega)+e^{-i\chi}\sin\theta\,\hat a_V(\omega),
\end{equation}
and likewise $\hat b_{\theta,\chi}(\omega)$ for the idler.

The source produces the Bell state $\ket{\Phi}$ with a separable spectrum that does not depend on polarization,
\begin{equation}
\ket{\Phi}=\frac{1}{\sqrt2}\int\!\mathrm{d}\omega_s\,\mathrm{d}\omega_i\,
G(\omega_s)G(\omega_i)\Big[\ad_H(\omega_s)\bd_H(\omega_i)+\ad_V(\omega_s)\bd_V(\omega_i)\Big]\vac ,
\end{equation}
with $\int|G(\omega_s)|^2\dw=\int|G(\omega_i)|^2\dw=1$, and $s/i$ corresponds to the signal $/$ idler photons. 
Introducing the wavepacket operators
\begin{equation}
\hat A_p^\dagger=\int\! G(\omega)\,\ad_p(\omega)\dw ,\qquad
\hat B_p^\dagger=\int\! G(\omega)\,\bd_p(\omega)\dw ,
\end{equation}
the state takes the compact form $\ket{\Phi}=\tfrac{1}{\sqrt2}\big(\hat A_H^\dagger\hat B_H^\dagger+\hat A_V^\dagger\hat B_V^\dagger\big)\vac$.
In the following, the idler acts as the herald and the signal is the heralded photon.

\subsection{Time delay on the signal}
The negative birefringent crystal BBO imparts a negative delay to the $V$ mode of the signal by $-\tau$, i.e., $\ad_V(\omega)\to e^{-i\omega\tau}\ad_V(\omega)$, with $\varphi(\lambda)=-\omega\tau+\varphi_0=-2\pi c\tau/\lambda+\varphi_0$ is the birefringent phase used in the main text.
The constant relative phase $\varphi_0$ between $H$ and $V$ mode adjusts extra small birefringent phase coming from the experimental misalignment and the resultant shifts the polarization pattern. 
The two-photon state thus becomes
\begin{equation}
\boxed{\ket{\phi_1}=\frac{1}{\sqrt2}\int\!\mathrm{d}\omega_s\,\mathrm{d}\omega_i\,
G(\omega_s)G(\omega_i)\Big[\ad_H(\omega_s)\bd_H(\omega_i)+e^{-i\omega_s\tau}\ad_V(\omega_s)\bd_V(\omega_i)\Big]\vac.}
\label{eq:svp1_operator}
\end{equation}
Eq.~\eqref{eq:svp1_operator} represents the complete form of the biphoton state of $\ket{\phi_1}$ mentioned in Eq.~(2) of the main text in the simplified notation.
Introducing a quarter wave plate with the fast axis at $45^\circ$, which transforms the signal modes as $\ad_H\rightarrow\ad_R=(\ad_H+i\,\ad_V)/\sqrt2$ and $\ad_V\rightarrow\ad_L\
=(i\,\ad_H+\ad_V)/\sqrt2$ (up to a global phase), results in the state
\begin{equation}
\boxed{\ket{\phi_2}=\frac{1}{2}\int\!\dw_s\dw_i G(\omega_s)G(\omega_i)\Big[\ad_H(\omega_s)\bd_H(\omega_i)+i\ad_V(\omega_s)\bd_H(\omega_i)
+ie^{-i\omega_s\tau}\ad_H(\omega_s)\bd_V(\omega_i)+e^{-i\omega_s\tau}\ad_V(\omega_s)\bd_V(\omega_i)\Big]\vac,}
\label{eq:svp2_operator}
\end{equation}
which corresponds to the state of Eq.~(3) of the main text.

\subsection{Heralded spectral vector photons}
Projecting the idler onto polarization state $(\theta_i,\chi_i)$ of the bi-photon state $\ket{\phi_1}$ heralds the signal in the state
\begin{equation}
\boxed{\ket{\psi_1}=\int\!\dw_s G(\omega_s)\Big[\cos\theta_i\,\ad_H(\omega_s)+e^{-i\chi_i}\sin\theta_i\,e^{-i\omega_s\tau}\,\ad_V(\omega_s)\Big]\vac}
\label{eq:psitau}
\end{equation}
Note that because the joint spectral distribution of the photon pair is separable, projecting the idler onto $\ket{D}$ ($\theta_i=\pi/4$, $\chi_i=0$), results heralding a spectrally pure signal photon state whose polarization changes across the spectrum. 
Hence, the heralding leads to the generation of a the spectral vector photon (SVP) of Eq.~(1) of the main text.

For the bi-photon state $\ket{\phi_2}$, for which a quarter-wave plate is placed after the crystal as described above, the heralding of signal photon through a polarization projection on  $(\theta_i,\chi_i)$ becomes
\begin{equation}
\boxed{\ket{\psi_2}=\frac{1}{\sqrt2}\int\!\dw_s G(\omega_s)\Big[\big(\cos\theta_i+i\,e^{-i\chi_i}\sin\theta_i\,e^{-i\omega_s\tau}\big)\ad_H(\omega_s)+\big(i\cos\theta_i+e^{-i\chi_i}\sin\theta_i\,e^{-i\omega_s\tau}\big)\ad_V(\omega_s)\Big]\vac}
\label{eq:psi2}
\end{equation}

\subsection{Frequency-resolved detection}
\begin{figure}[htbp]
\centering
\includegraphics[width=0.5\textwidth]{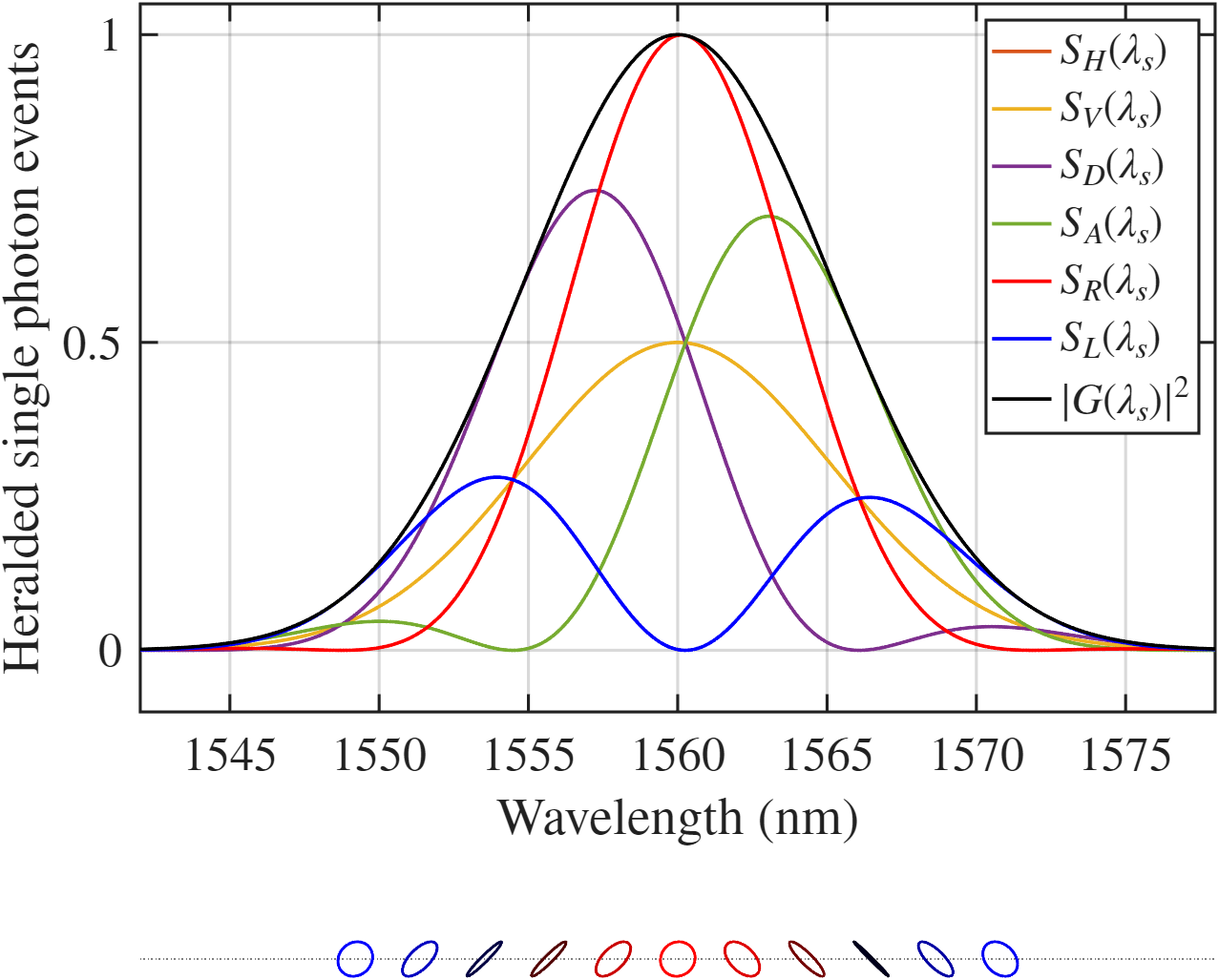}
\caption{Simulated heralded signal spectra, from Eq.~\eqref{stokes_svp1}, for a Gaussian $|G(\lambda_s)|^2$ of 12~nm FWHM centered at 1560~nm (with an adjustment of $\varphi_0$), idler projected onto $\ket{D}$ and a birefringent time delay $\tau_s=350$~fs on the signal. Bottom: polarization ellipses of the heralded signal (red: right circular, blue: left circular, black: linear).}
\label{supp.fig.sim}
\end{figure}

To reveal the spectral polarization structure, the signal is further projected onto polarization state $(\theta_s,\chi_s)$ and detected resolving the signal frequency $\omega_s$. 
For $\ket{\psi_1}$, the corresponding spectral amplitude is
\begin{equation}
\bvac\hat a_{\theta_s,\chi_s}(\omega_s)\ket{\psi_1}
=G(\omega_s)\Big[\cos\theta_s\cos\theta_i+e^{-i(\chi_s+\chi_i)}\sin\theta_s\sin\theta_i\,e^{-i\omega_s\tau}\Big],
\end{equation}
which gives the heralded signal spectrum
\begin{equation}
\label{eq:S}
\boxed{\begin{aligned}
S(\omega_s)=|G(\omega_s)|^2\Big[&\cos^2\theta_s\cos^2\theta_i+\sin^2\theta_s\sin^2\theta_i\\
&+2\cos\theta_s\cos\theta_i\sin\theta_s\sin\theta_i\cos(\omega_s\tau+\chi_s+\chi_i)\Big]
\end{aligned}}
\end{equation}
For the idler projected onto $\ket{D}$, the six signal projections $\ket{H}=(0,0)$, $\ket{V}=(\pi/2,0)$, $\ket{D}=(\pi/4,0)$, $\ket{A}=(\pi/4,\pi)$, $\ket{R}=(\pi/4,\pi/2)$ and $\ket{L}=(\pi/4,-\pi/2)$ yield the single photon Stokes parameters
\begin{equation}
\ket{\psi_1}:\quad
\begin{aligned}
S_H(\omega_s)&=S_V(\omega_s)=\tfrac12|G(\omega_s)|^2,\\
S_{D,A}(\omega_s)&=\tfrac12|G(\omega_s)|^2\big[1\mp\cos(\omega_s\tau)\big],\\
S_{R,L}(\omega_s)&=\tfrac12|G(\omega_s)|^2\big[1\mp\sin(\omega_s\tau)\big].
\label{stokes_svp1}
\end{aligned}
\end{equation}
Hence, the $H$ and $V$ projections show no spectral fringes, while the $D/A$ and $R/L$ projections show complementary fringes with a period of $2\pi/\tau$, shifted by a quarter period with respect to each other.
The polarization of $\ket{\psi_1}$ thus evolves as $L\rightarrow D\rightarrow R\rightarrow A$ across the spectrum.
The Stokes parameters are plotted in Fig.~\ref{supp.fig.sim} with the appropriate conversion from $\omega$ to wavelength $\lambda$.
With the adjustment of constant relative phase factor it agrees with the experimental observation shown in Fig.~(2) of the main text.

Similarly, for $\ket{\psi_2}$, the same projections yield
\begin{equation}
\ket{\psi_2}:\quad
\begin{aligned}
S_{H,V}(\omega_s)&=\tfrac12|G(\omega_s)|^2\big[1\pm\sin(\omega_s\tau)\big],\\
S_{D,A}(\omega_s)&=\tfrac12|G(\omega_s)|^2\big[1\pm\cos(\omega_s\tau)\big],\\
S_R(\omega_s)&=S_L(\omega_s)=\tfrac12|G(\omega_s)|^2,
\end{aligned}
\end{equation}
i.e., the quarter-wave plate moves the fringe-free pair from $H/V$ to $R/L$, such that the polarization of $\ket{\psi_2}$ evolves through linear states only, $H\rightarrow D\rightarrow V\rightarrow A$. 
In both cases, each pair of orthogonal projections sums to $|G(\omega_s)|^2$. 
These are the spectral signatures of the SVPs measured in Fig.~2 of the main text and Fig.~\ref{supp.fig3}, and simulated in Fig.~\ref{supp.fig.sim}.

\subsection{Entangled SVP pair}
To structure both photons, a quarter-wave plate (fast axis at $45^\circ$) is placed before the birefringent crystal of the signal, and a second crystal with delay $\tau_i$ is placed in the idler path. 
Starting from $\ket{\Phi}$, the quarter-wave plate transforms the signal modes as before as $\ad_H\rightarrow\ad_R=(\ad_H+i\,\ad_V)/\sqrt2$ and $\ad_V\rightarrow\ad_L\
=(i\,\ad_H+\ad_V)/\sqrt2$, and the crystals delay the vertical modes of both photons, $\ad_V(\omega_s)\rightarrow e^{-i\omega_s\tau_s}\ad_V(\omega_s)$ and $\bd_V(\omega_i)\rightarrow e^{-i\omega_i\tau_i}\bd_V(\omega_i)$. 
The biphoton state becomes
\begin{equation}
\boxed{
\begin{aligned}
\ket{\phi_{2p}}=\frac{1}{2}\int\!\mathrm{d}\omega_s\,\mathrm{d}\omega_i\,G(\omega_s)G(\omega_i)\Big[
&\ad_H(\omega_s)\bd_H(\omega_i)
+i\,e^{-i\omega_s\tau_s}\,\ad_V(\omega_s)\bd_H(\omega_i)\\
+\,&i\,e^{-i\omega_i\tau_i}\,\ad_H(\omega_s)\bd_V(\omega_i)
+e^{-i(\omega_s\tau_s+\omega_i\tau_i)}\,\ad_V(\omega_s)\bd_V(\omega_i)\Big]\vac ,
\end{aligned}}
\label{eq:Phi2}
\end{equation}
which corresponds to the state of Eq.~(5) of the main text if rewritten in terms of Bell states as we show in the next section.

\section{Spectral structuring of entanglement}
In this section, we present the mathematical details for the spectral structuring of entanglement, which becomes particularly easy to see when the generated states are expressed in terms of Bell states.
To make this easy to see, we use the simplified representation as we used in the main text, i.e., express the results in terms of spectrally varying polarization states instead of the operator notation utilized above. Additionally, we express the spectral behavior in terms of wavelengths ($\lambda=\frac{2\pi c}{\omega}$) instead of frequencies, which is the variable commonly used in experiments such that we can compare it to our experimental results.

First, the state $\ket{\phi_1}$ of Eq.~\eqref{eq:svp1_operator} can be written as
\begin{equation}
\ket{\phi_1}=G(\lambda_s)G(\lambda_i)\,e^{i\varphi(\lambda_s)/2}\Big[\cos(\varphi(\lambda_s)/2)\,\tfrac{1}{\sqrt2}\big(\ket{H_s}\ket{H_i}+\ket{V_s}\ket{V_i}\big)
-i\sin(\varphi(\lambda_s)/2)\,\tfrac{1}{\sqrt2}\big(\ket{H_s}\ket{H_i}-\ket{V_s}\ket{V_i}\big)\Big],
\label{eq:svp1_ent}
\end{equation}
i.e., it oscillates between the two standard Bell states $(\ket{H_s}\ket{H_i}\pm\ket{V_s}\ket{V_i})/\sqrt2$ across the signal spectrum.

Next, we discuss the state $\ket{\phi_2}$ of Eq.~\eqref{eq:svp2_operator}. We can rewrite it in its simplified form, use Euler's formula, and express the signal photon's polarization in the $H/V$-basis as well as the idler photon's polarization in the $R/L$-basis, such that we obtain 
\begin{equation}
\boxed{
   \begin{aligned}
    \ket{\phi_2}=\frac{1}{\sqrt{2}}G(\lambda_s) G(\lambda_i) e^{i\varphi(\lambda_s)/2}\Big[\cos[\varphi(\lambda_s)/2]\,\big(\ket{H_s}\ket{R_i}+i \ket{V_s}\ket{L_i}\big)\\
 -\,i\sin[\varphi(\lambda_s)/2]\,\big(\ket{H_s}\ket{L_i}+i\ket{V_s}\ket{R_i}\big)\Big],
\label{eq.phi2}
\end{aligned}} 
\end{equation}
where $G(\lambda_s)$ and $G(\lambda_i)$ label the two separable, normalized spectral envelopes of signal and idler, and $\varphi(\lambda_s)$ is the birefringent-induced phase across the spectral (wavelength $\lambda_s$) domain of photon $s$ and corresponds to $\varphi(\lambda_s) = -2\pi\tau_s c/\lambda_s + \varphi_0$ with $\tau_s$ being the introduced time delay by the birefringent crystal.
We find with changing $\lambda_s$, that the entangled state oscillates continuously between the two orthogonal, maximally entangled states $\tfrac{1}{\sqrt{2}}(\ket{H_s}\ket{R_i} + i \ket{V_s}\ket{L_i})$ and $\tfrac{1}{\sqrt{2}}(\ket{H_s}\ket{L_i}+ i \ket{V_s}\ket{R_i})$ (see Eq.~(4) and Fig.~4(b) of the main text) while the degree of entanglement remains maximal throughout.

Next, when we study the state $\ket{\phi_{2p}}$ of Eq.~\eqref{eq:Phi2} for which both photons are spectrally modulated.
Following the same strategy as before, the state can be expressed as
\begin{eqnarray}
\ket{\phi_{2p}}=&& \frac{1}{\sqrt{2}}G(\lambda_s) G(\lambda_i) e^{i(\varphi(\lambda_s)+\varphi(\lambda_i))/2}\times\nonumber\\
&\Bigg[&i\cos{\varphi(\lambda_s)/2}\ \sin{\varphi(\lambda_i)/2} (\ket{H_s}\ket{R_i} + \ket{V_s}\ket{L_i}) \nonumber\\  &+&\sin{[\varphi(\lambda_s)/2]}\ \sin{[\varphi(\lambda_i)/2]} (\ket{H_s}\ket{R_i} - \ket{V_s}\ket{L_i})\nonumber \\ &-&\cos{[\varphi(\lambda_s)/2]}\ \cos{[\varphi(\lambda_i)/2]} (\ket{H_s}\ket{L_i} + \ket{V_s}\ket{R_i})\nonumber \\  
&+& i\sin{[\varphi(\lambda_s)/2]}\ \cos{[\varphi(\lambda_i)/2]} (\ket{H_s}\ket{L_i} - \ket{V_s}\ket{R_i})\Bigg]
\label{eq.ent}
\end{eqnarray}
Using the Bell state definition as introduced in the main text, i.e., $\{\ket{\Phi^\pm}=\tfrac{1}{\sqrt2}(\ket{H_s}\ket{R_i} \pm \ket{V_s}\ket{L_i}),\ \ket{\Psi^\pm}=\tfrac{1}{\sqrt2}(\ket{H_s}\ket{L_i} \pm \ket{V_s}\ket{R_i})\}$, we obtain the state of Eq.~(5) of the main text.
To show the spectral location of the different Bell states states, we can calculate the overlaps of the state $\ket{\phi_{2p}}$ with these four Bell states (ignoring the joint spectral envelope) resulting in
\begin{equation}
   \boxed{
\begin{aligned}
\left|\langle\Phi^{+}|\phi_{2p}\rangle\right|^2=\cos^2(\varphi(\lambda_s)/2)\sin^2(\varphi(\lambda_i)/2),\ \left|\langle\Phi^{-}|\phi_{2p}\rangle\right|^2=\sin^2(\varphi(\lambda_s)/2)\sin^2(\varphi(\lambda_i)/2),\\ \left|\langle\Psi^{+}|\phi_{2p}\rangle\right|^2=\cos^2(\varphi(\lambda_s)/2)\cos^2(\varphi(\lambda_i)/2),\ \left|\langle\Psi^{-}|\phi_{2p}\rangle\right|^2=\sin^2(\varphi(\lambda_s)/2)\cos^2(\varphi(\lambda_i)/2).
\label{eq.overlap}
\end{aligned}}
\end{equation}

Eq.~\eqref{eq.overlap} is used to plot the overlaps in Fig.~5 in the main text. 
These wavelength-varying overlaps confirm the presence of Bell states in different spectral regions of the joint spectrum of the two photons and therefore, confirms the spectral structuring of entanglement.

\section{Experimental details}

\begin{figure}[htbp]
  \centering
  \includegraphics[width=15cm]{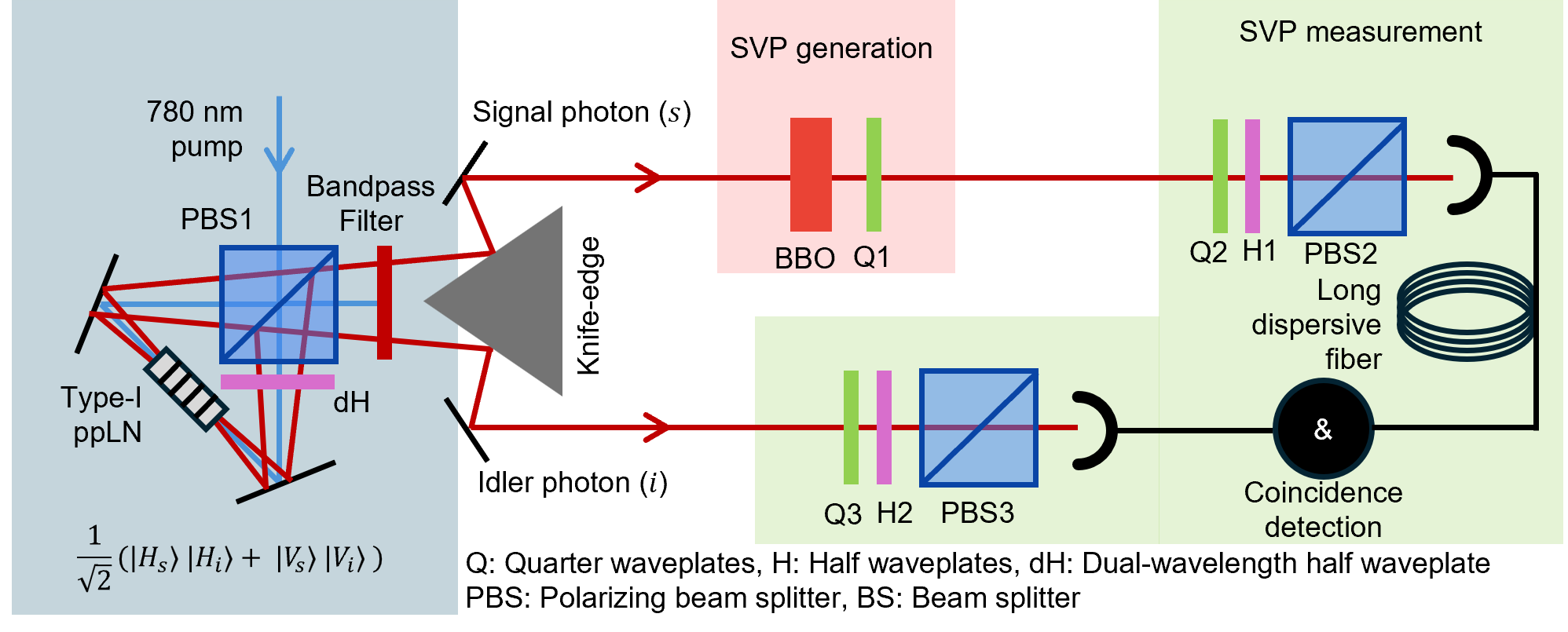}
\caption{Experimental setup to generate polarization-entangled SVPs.}
\label{supp.fig1}
\end{figure}

\begin{figure}[htbp]
  \centering
  \includegraphics[width=0.5\textwidth]{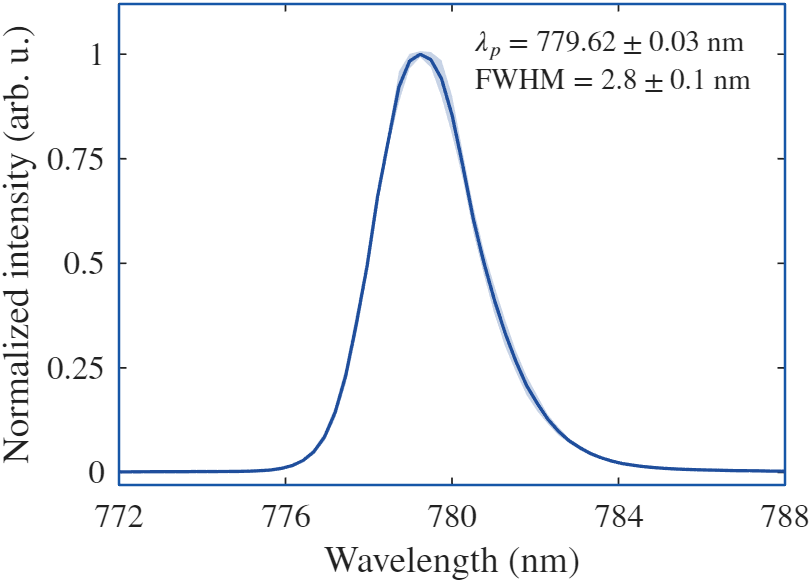}
\caption{Measured spectrum of the 780~nm pump laser having a central wavelength of $\lambda_p = 779.62 \pm 0.03$~nm and a full width at half maximum of $2.8 \pm 0.1$~nm.}
\label{supp.figpump}
\end{figure}

We generate polarization-entangled photon pairs by using spontaneous parametric down-conversion (SPDC) in a type-I periodically poled lithium niobate (ppLN) crystal placed inside a Sagnac interferometer (Fig.~\ref{supp.fig1}) as a source. 
The source is pumped by a diagonally polarized $780~\text{nm}$ pulsed laser ($\sim\!220~\text{fs}$ pulse width, $80~\text{MHz}$ repetition rate). 
The measured pump spectrum is provided in Fig.~\ref{supp.figpump}.
The nonlinear crystal is a $10~\text{mm}$-long ppLN with a poling period of $20.3~\mu\text{m}$, operated near room temperature, and phase-matches an $e$ (extraordinary)-polarized pump to $o$ (ordinary)-polarized photon pairs.

The Sagnac loop is formed by a polarizing beam splitter (PBS1) and a dual-wavelength half-wave plate (dH) oriented at $45^{\circ}$, and is traversed by the pump in both directions. 
In the counter-clockwise direction, the $e$-polarized component of the pump is reflected at PBS1 and pumps the crystal directly, producing $o$-polarized pairs; these are rotated to $e$ by the dH and exit the loop by reflecting at PBS1. 

In the clockwise direction, the $o$-polarized pump component is transmitted through PBS1 and rotated to $e$ by the dH before reaching the crystal, producing $o$-polarized pairs that exit through the transmitted port of PBS1.
Because the two counter-propagating processes are coherent and indistinguishable, a diagonally polarized pump yields the polarization-entangled state $\tfrac{1}{\sqrt{2}}(\ket{H_s}\ket{H_i}+\ket{V_s}\ket{V_i})$, where $H$/$V$
denote horizontal/vertical polarization of the signal ($s$) and idler ($i$)
photons aligned to $o$ and $e$-axes of the crystal respectively.
 
\begin{figure}[htbp]
  \centering
  \includegraphics[width=15cm]{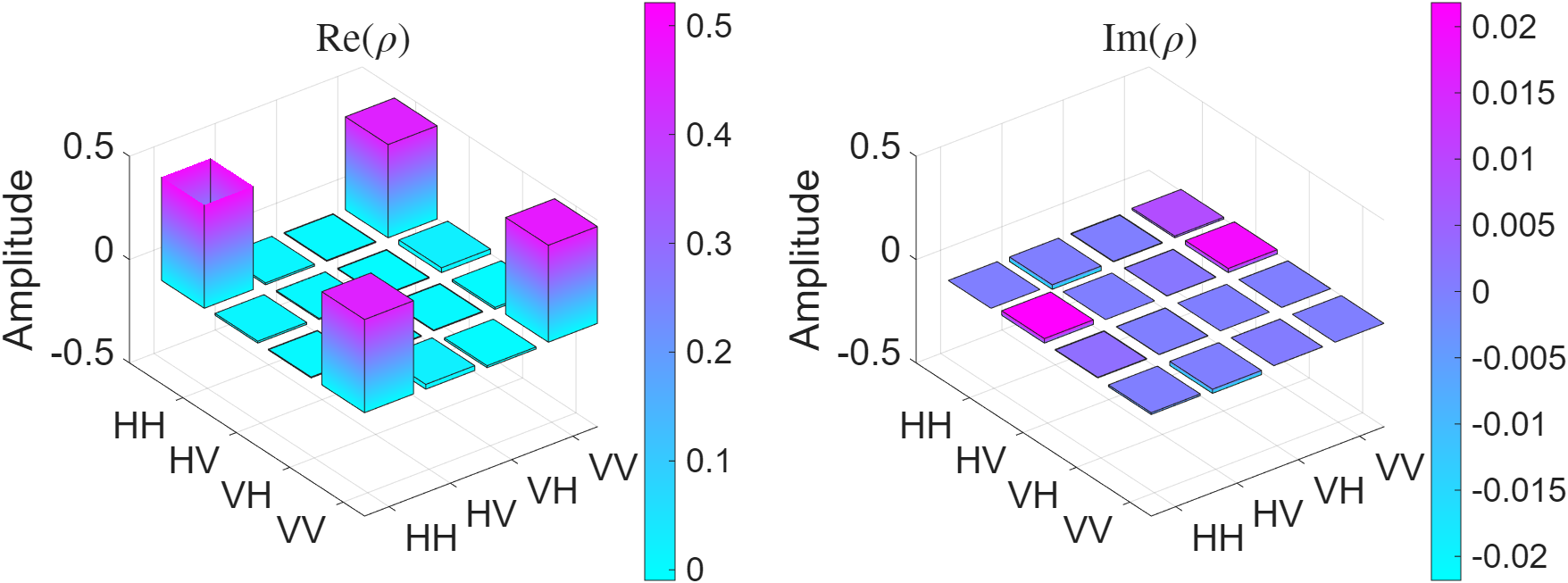}
\caption{Measured density matrix of the entanglement source confirming that we have $\tfrac{1}{\sqrt{2}}(\ket{H_s}\ket{H_i}+\ket{V_s}\ket{V_i})$.}
\label{supp.fig2}
\end{figure}

\begin{figure}[htbp]
  \centering
  \includegraphics[width=\linewidth]{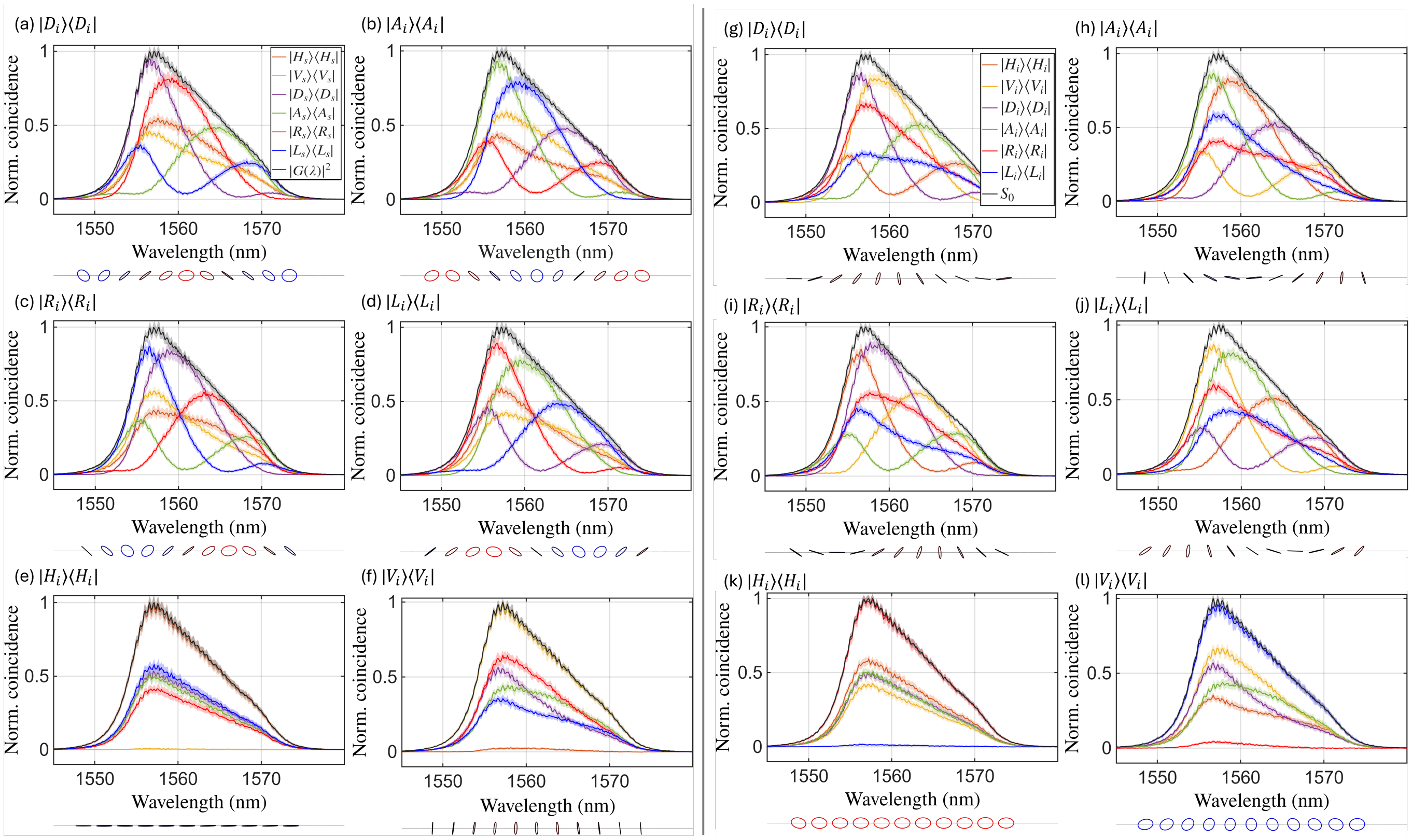}
\caption{Wavelength resolved polarization tomography of SVP $\ket{\psi_1}$ (heralded from $\ket{\phi_1}$) ((a)-(f)) and $\ket{\psi_2}$ (heralded from $\ket{\phi_2}$) ((g)-(l)). Each sub-figure corresponds to a specific polarization projection of $i$ photon, $\ket{P_i}\bra{P_i}$ with $P\in\{D,A,R,L,H,V\}$, which heralds the signal photon into different spectral polarization textures. 
For every herald, six polarization resolved $\ket{P_s}\bra{P_s}$ spectra of signal photon together with spectral envelop $|G(\lambda)|^2$ are presented with different coloured lines. 
Shaded bands denote the statistical uncertainty from $20$ measurements of each $1$ minute long. 
The reconstructed wavelength-resolved polarization ellipses are shown at the bottom of each sub-figure as a function of wavelength.
The red to blue colour gradient indicates transition from right to left circular polarization respectively.
For horizontal and vertical idler projections, the heralded photons possess a spectrally homogeneous polarization and do not give rise to an SVP.}
\label{supp.fig3}
\end{figure}

We operate the source in a slightly non-collinear geometry: the crystal temperature is set so that the pairs emerge at an opening angle of $\approx\!2^{\circ}$, allowing the signal and idler to be separated at the Fourier plane of the crystal with a knife-edge prism. 
Each photon is spectrally filtered by a $12~\text{nm}$ bandpass filter centered at $1560~\text{nm}$; this filtering yields spectrally pure, polarization-entangled photon pairs.
We first do polarization tomography to measure the biphoton polarization state and the density matrix is presented in Fig.~\ref{supp.fig2}.

The two photons are then directed to the SVP generation and measurement stages. 
In the SVP-generation stage, for the biphoton state $\ket{\phi_1}$, the signal photon $s$ passes through only one birefringent crystal (BBO) of $2$~mm thickness having cut angle $41.8^{\circ}$ imparting a group delay of $350$~fs between $H$ and $V$ polarization component of the photon. 
For the bi-photon state $\ket{\phi_2}$, an additional quarter waveplate (Q1) is added after the BBO crystal. 

In the measurement stage, each photon is polarization-analyzed with a quarter waveplate, half waveplate, and polarizing beam splitter (Q2/H1/PBS2 for $s$; Q3/H2/PBS3 for $i$) and is coupled into single-mode fiber. 
The signal photon $s$ propagates through a long single-mode fiber spool (resultant chromatic dispersion $\sim120\,\text{ps/nm}$) that performs a dispersive Fourier transformation, mapping its wavelength onto arrival time. 
The photons are detected with superconducting-nanowire single-photon detectors (SNSPDs) and registered in coincidence with a time tagger, from which the polarization-resolved spectra are obtained.

In the next stage when we modulated both photons to be SVPs and map all four Bell states in the joint spectrum of the photons, we used for each photon a pair of BBOs each of thickness $2$~mm, having cut angle $41.8^{\circ}$, and $29.8^{\circ}$ producing a resultant birefringent group delay of $\sim550$~fs.
For the joint-spectrum measurements (Fig.~1(b)II. of the main text), the idler photon $i$ additionally passes through another long fiber spool (resultant chromatic dispersion $\sim170\,\text{ps/nm}$). 
The polarization tomography setup remains the same.
However, a $3$-fold coincidence histogram is recorded using an external reference pulse of $\sim220$~fs pulse width and $80$~MHz repetition rate, which we obtain by splitting a small part from the pump laser and detecting it with a fast photo diode (DET08CL/M, Thorlabs, USA).

\section{Experimentally measured spectral vector photons}
In this section we present the wavelength dependent coincidences for different polarization projections on photons $s$ and $i$ and the construction of polarization ellipses across the spectrum of SVPs.

\section{Joint spectral measurement}
\begin{figure}[htbp]
  \centering
  \includegraphics[width=0.8\linewidth]{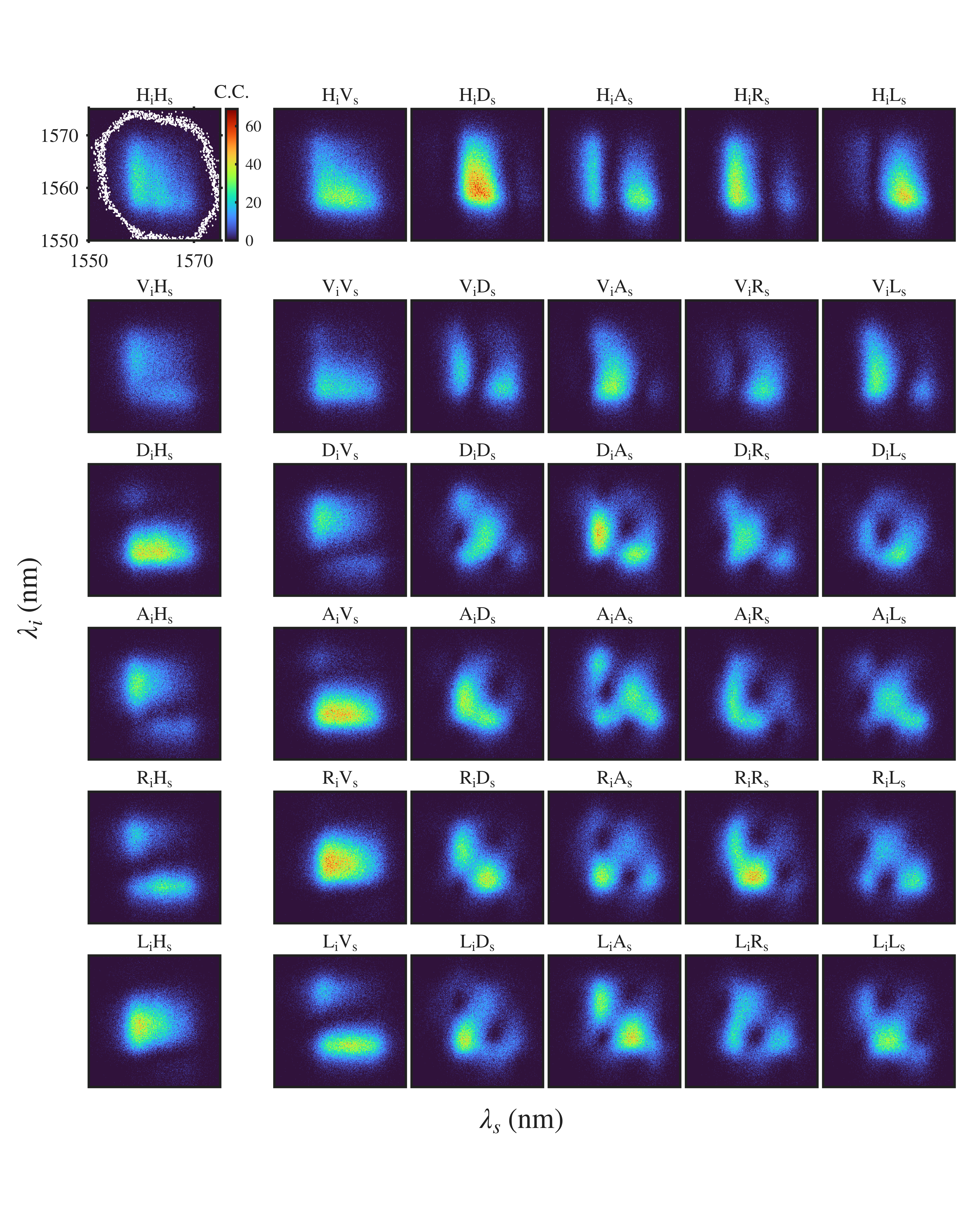}
\caption{Measured joint spectral intensities of the two spectrally structured photons for all 36 combinations of polarization projections. 
Each panel shows the three-fold coincidence counts (C.C.) as a function of the signal wavelength $\lambda_s$ (horizontal) and the idler wavelength $\lambda_i$ (vertical) for the projection $\ket{P_i}\!\bra{P_i}\otimes\ket{Q_s}\!\bra{Q_s}$ indicated above it, with $P,Q\in\{H,V,D,A,R,L\}$; rows correspond to the idler projection and columns to the signal projection. All panels share the wavelength axes (1550--1575~nm). 
The white dashed contour in $\mathrm{H_iH_s}$ panel marks the spectral region where the total coincidence counts over all 36 projections are at least $1\%$ of their maximum value. This region is used for quantum state reconstruction.
Integration time per projection: 10~min}
\label{fig_supp_jsi}
\end{figure}

We present the joint spectral intensities  for all 36 polarization projections measured through 3-fold coincidence histogram in Fig.~\ref{fig_supp_jsi}.
From these 36 measurements, the two-photon polarization density matrix is reconstructed in each spectral macro-bin constructed by combining 2$\times$2 neighbouring original bins in $(\lambda_s,\lambda_i)$. 
This increases the number of counts per bin and reduces the computation time, while the resulting bin width becomes $\approx0.3$~nm.

\end{document}